%% file: main.tex
\documentclass[conference]{IEEEtran}
\IEEEoverridecommandlockouts

\usepackage[english]{babel}
\usepackage{cite}
\usepackage{mathtools}
\usepackage{amsfonts}
\usepackage{dsfont}
\usepackage{algorithmic}
\usepackage{textcomp}
\usepackage{xcolor}
\usepackage{booktabs}
\usepackage{tabularx}
\usepackage{makecell}
\usepackage{siunitx}
\usepackage[colorlinks=true]{hyperref}
\usepackage{multirow}
\usepackage{amsthm}
\theoremstyle{plain}
\newtheorem{theorem}{Theorem}[section]

\theoremstyle{definition}

\usepackage{subcaption}

\usepackage{graphicx}
\graphicspath{{./figures/}}
\DeclareGraphicsExtensions{.pdf, .jpg, .png, .ps, .eps}
\input{tikzoptions.tex}

\usepackage{listings}
\definecolor{cbblue}{RGB}{0,102,204}   
\definecolor{cborange}{RGB}{230,97,0}  
\definecolor{cbcyan}{RGB}{0,153,153}   
\definecolor{cbgreen}{RGB}{0,153,51}   
\definecolor{bg}{RGB}{247,247,247}

\lstdefinelanguage{CColorBlind}{
  language=C,
  morekeywords={size_t,ulong},
  sensitive=true
}

\lstdefinestyle{cstyle}{
  backgroundcolor=\color{bg},
  basicstyle=\ttfamily\small,
  numbers=left,
  numberstyle=\tiny\color{gray},
  numbersep=6pt,
  frame=single,
  rulecolor=\color{black!30},
  frameround=tttt,
  language=CColorBlind,
  keywordstyle=\color{cbblue}\bfseries,
  commentstyle=\color{cborange}\itshape,
  stringstyle=\color{cbcyan},
  identifierstyle=\color{black},
  moredelim=[is][\color{cbgreen}]{/*FUNC*/}{/*ENDFUNC*/},
  showstringspaces=false,
  breaklines=true,
  tabsize=4,
  captionpos=b
}

\DeclareMathOperator{\diag}{diag}
\DeclareMathOperator{\real}{Re}
\DeclareMathOperator{\imag}{Im}

\begin{document}

\title{Accelerating Fast Fourier Transforms with the \\ RISC-V Vector Extension}

\author{%
    \IEEEauthorblockN{%
        Daniel Seibel, Kaveh Haghighi Mood, Stepan Nassyr, Prateek Chawla, Jayesh Badwaik, Andreas Herten%
    }\vspace*{0.3\baselineskip}
    \IEEEauthorblockA{%
        J{\"u}lich Supercomputing Centre \\
        Forschungszentrum J{\"u}lich\\
        J{\"u}lich, Germany \\
        d.seibel@fz-juelich.de%
    }
}

\maketitle

\begin{abstract}
  The RISC-V Vector extension (RVV) enables greater flexibility for Single Instruction, Multiple Data~(SIMD) and vector processing compared to established extensions like AVX for x86.
  For Fast Fourier transforms~(FFTs) in particular, variable vector lengths, strided and segmented loads and stores, and advanced permutation instructions allow for novel vectorization strategies previously not feasible with traditional SIMD.
  In this work, different vectorization schemes for FFTs are derived by systematically matching these unique RVV features to complex data flows and arithmetic operations found in the computational kernels.
  The resulting vectorized FFT algorithms are then rigorously evaluated on a wide range of RVV 1.0 hardware, including the SpacemiT K1 and K3, the Sophon SG2044, and the SiFive X280.
  The results demonstrate that achieving high performance across these platforms requires at least four distinct vectorization paths, as the optimal strategy depends heavily on the hardware.
  Ultimately, these results highlight the necessity of dynamic kernel selection at run-time to sustain optimal performance in FFT across the heterogeneous RISC-V ecosystem.
  Such auto-tuning framework is part of the next release of juFFTe, a RISC-V optmized FFT library developed by the authors.
\end{abstract}


\input{introduction}
\input{algorithm}
\input{vectorization}

\input{benchmarks}
\input{conclusion}

\section*{Acknowledgment}

\bibliographystyle{IEEEtran}
\bibliography{IEEEabrv,main}

\end{document}

%% file: tikzoptions.tex
\usepackage{tikz}
\usepackage{tikzscale}
\usetikzlibrary{decorations.markings,shapes.geometric,calc,positioning,patterns,matrix,overlay-beamer-styles}
\pgfdeclarelayer{edgelayer}
\pgfdeclarelayer{nodelayer}
\pgfsetlayers{edgelayer,nodelayer,main}
\tikzstyle{none}=[inner sep=0pt]
\usepackage{pgfplots}
\usepgfplotslibrary{patchplots}
\usepackage{pgfplotstable}
\pgfplotsset{compat=1.18,table/col sep=semicolon}

\definecolor{myblue}{HTML}{4477AA}
\definecolor{myred}{HTML}{EE6677}
\definecolor{mygreen}{HTML}{228833}
\definecolor{myyellow}{HTML}{CCBB44}
\definecolor{mycyan}{HTML}{66CCEE}
\definecolor{mypurple}{HTML}{AA3377}
\definecolor{mygrey}{HTML}{BBBBBB}

\colorlet{color1}{myblue}
\colorlet{color2}{myred}
\colorlet{color3}{myyellow}
\colorlet{color4}{mygreen}
\colorlet{color5}{mycyan}
\colorlet{color6}{mypurple}
\colorlet{color7}{mygrey}

\pgfplotsset{
  cycle list = {
    {color1, thick, mark=*},
    {color2, thick, mark=square*},
    {color3, thick, mark=triangle*},
    {color4, thick, mark=diamond*},
    {color5, thick, mark=pentagon*},
    {color6, thick, mark=x}
  }
}
\pgfplotsset{/pgfplots/bar cycle list/.style={/pgfplots/cycle list={{fill=color1},{fill=color2},{fill=color3},{fill=color4},{fill=color5},{fill=color6}}},}

\pgfplotsset{colormap={mybluered}{
    rgb255=(54,75,154)
    rgb255=(74,123,183)
    rgb255=(110,166,205)
    rgb255=(152,202,225)
    rgb255=(194,228,239)
    rgb255=(234,236,204)
    rgb255=(254,218,139)
    rgb255=(253,179,102)
    rgb255=(246,126,75)
    rgb255=(221,61,45)
    rgb255=(165,0,38)
}} 

\pgfplotsset{
  discard if not/.style 2 args={
    x filter/.append code={
      \edef\tempa{\thisrow{#1}}
      \edef\tempb{#2}
      \ifx\tempa\tempb%
      \else
      \fi
    }
  }
}

\pgfplotsset{
      scatter bg/.style={
        only marks,
        mark size=0.7pt,
        opacity=0.3,
        forget plot,
        on layer=axis background,
        mark layer=like plot
      }
} 

\pgfplotsset{
    smooth line/.style={
        mark options={draw opacity=0, fill opacity=0},
    }
}

\pgfplotsset{
    every axis legend/.append style={
        font=\footnotesize,
        legend image post style={
            xscale=0.8,
            yscale=0.8,
            mark options={scale=0.8} 
        }
    }
}

%% file: introduction.tex
\section{Introduction}
The fast Fourier transform (FFT) is one of the most significant numerical algorithms in science and engineering, with applications ranging from signal processing~\cite{Proakis1996} to computational mathematics~\cite{Boyd2001} and physics~\cite{Buchheit2023} relying on its speed and efficiency.
Due to its importance, robust and highly optimized implementations like FFTW3~\cite{FFTW3}, FFTE~\cite{FFTE} and juFFTe~\cite{JUFFTE_ISC26} stand alongside BLAS and LAPACK as essential cornerstones of High-Performance Computing (HPC).
In order to maximize performance, FFTs need to be meticulously optimized for the target hardware with careful consideration of both algorithmic and architecture-specific aspects. 

While many different FFT frameworks like the classical Cooley-Tukey~\cite{Cooley1965} or Stockham~\cite{Stockham1966} exist, at their core they all decompose large transforms into smaller yet computationally intensive kernels.
Whether and how these kernels can be accelerated effectively is mainly driven by the specific characteristics of the hardware such as cache and memory configurations and vector capabilities like Single Instruction, Multiple Data (SIMD).
In practice, kernels are therefore often written in highly tuned assembly code or utilize compiler intrinsics~\cite{TakahashiFranchetti2020}, thereby sacrificing portability for performance.

In this regard, the emergence of new instruction set architectures (ISA) does not merely pose the question of portability, but instead presents a distinct opportunity to rethink traditional algorithm design and discover novel vectorization approaches enabled by special hardware features.
The open and royalty-free RISC-V ISA provides an example of such an architectural shift.
Although historically focused on low-power embedded systems, RISC-V is increasingly being adopted within the HPC landscape with the ratification of its vector extension in 2021, called the RISC-V Vector extension (RVV~1.0)~\cite{RVV1.0}.
Unlike conventional fixed-width SIMD architectures such as AVX-512, RVV adopts a vector-length-agnostic paradigm with vector lengths up to \qty{64}{\kibi\bit}, seamlessly bridging short-SIMD and long-vector execution models.
Moreover, RVV provides sophisticated load and store instructions for array of structs like complex-valued data with strided or general offsets, powerful in-lane permutation instructions that can transpose data inside vector registers without resorting to the stack, and support for mixed-precision workloads via narrowing and widening arithmetic instructions.

Leveraging RVV features to accelerate HPC kernels such as FFT is an active area of ongoing research.
Vizcaino et al.~\cite{Vizcaino2023} explore and evaluate different FFT algorithms on an experimental prototype accelerator supporting RVV with long vectors and compare the results to the NEC SX-Aurora VE vector processor.
They show how RVV's powerful in-lane permutation instructions can be used to fully utilize the vector length by collapsing loops in the FFT kernel, thereby improving performance.
More recently in~\cite{Brown2025}, Brown evaluates the Sophon SG2044, the first server-grade RISC-V CPU with RVV support, in a series of HPC benchmarks and assesses its competitiveness against established ARM and x86 CPUs.
The optimization of sparse matrix-vector multiplication with RVV is considered in~\cite{Tomas2026} with comprehensive benchmarks on the EPAC long-vector test-chip.
In~\cite{ukrgen2026}, the authors propose \texttt{ukrgen}, a portable tool for the generation of high-performance assembly code for the computational kernels part of BLAS Level 3, with full support for RVV~1.0.
By integrating the generated kernels into BLIS~\cite{BLIS}, the resulting BLAS implementation is able to outperform reference RVV ports of BLIS and OpenBLAS.
With the ratification of multiple matrix extensions for RISC-V on the horizon, optimizing FFT kernels for matrix multiplication units like in~\cite{OpenFFT-SME} for ARM's SME will become important.
In~\cite{RVV_ISC26}, the authors test a wide range of newly released RVV-ready hardware with a particular focus on RVV-centered micro-benchmarks and HPC workloads like dense matrix-multiplication and FFT.
The authors have also published their high-performance FFT library called juFFTe\footnote{\url{https://github.com/FZJ-JSC/juFFTe}} in~\cite{JUFFTE_ISC26} and compare it to FFTW3~\cite{RVV_FFTW3} on state-of-the-art RISC-V hardware.

Although RVV-compatible libraries like FFTW3 or juFFTe already exist, the systematic derivation and adaptation of FFT algorithms to the unique features of RVV remains largely unexplored.
Building upon previous research~\cite{RVV_ISC26,JUFFTE_ISC26}, our primary contribution is the detailed analysis and empirical evaluation of multiple RVV-driven vectorization strategies for FFT.
We compare these approaches across a diverse suite of newly available RISC-V platforms: the SpacemiT K1 and K3, the Sophon SG2044, and the SiFive X280, all supporting RVV~1.0 with different vector lengths and characteristics.
To the best of our knowledge, this is the first comprehensive study dedicated to the vectorization of FFT kernels on ratified RVV~1.0 hardware.

The paper is organized as follows: After a short overview of the Stockham FFT algorithm in Section~\ref{sec:algo}, three vectorization strategies enabled by the design principles of RVV are derived and analyzed in Section~\ref{sec:vectorization}.
Finally, the performance of the proposed vectorization approaches is thoroughly evaluated and compared across the different RVV platforms in Section~\ref{sec:benchmarks}.

%% file: algorithm.tex
\section{Algorithmic aspects}\label{sec:algo}
\subsection{Radix-Splitting}\label{sec:radix_splitting}
The discrete Fourier transform (DFT) of a complex vector
$x = {(x_0,\ldots, x_{n-1})}^\top\in\mathbb{C}^n$ is defined by
\[
  y_k = \sum_{j=0}^{n-1} \omega_n^{kj} x_j, \quad k=0,\ldots,n-1,
\]
where $\omega_n^{kj} = \exp \left(-2\pi \imath\, kj / n \right)$ with $\imath^2 = -1$. 
It can be written as the matrix-vector product $y = F_n x$ with $F_n \in\mathbb{C}^{n\times n}$ and entries ${\left(F_m\right)}_{kj}=\omega_n^{kj}$.
If $N = r c$, then
\[
  x_{r\times c}[i,j] = x_{rj + i}
\]
is obtained by reshaping $x$ into a two-dimensional, column-major-ordered $r\times c$ array.
Transposition of the array changes the orientation from column-major to row-major.
Central to the concept of fast Fourier transforms is the so called radix-splitting.

\begin{theorem}[Radix-splitting~{\cite[Theorem 2.1.6]{VanLoan1992}}]\label{thm:radix_splitting}
  If $n = r m$ and $x\in\mathbb{C}^n$, then
  \[
    {\left( F_n x\right)}_{m\times r} = \left[ F_n[0:m-1,0:r-1]
      \odot \left(F_m x_{r\times m}^\top \right)\right] F_r.
  \]
  Here, $\odot$ denotes the Hadamard product or point-wise multiplication defined by
  \[
    \left(A \odot B\right)_{k\ell} = A_{k\ell} B_{k\ell}\quad
    \text{for } 0\le k < m,\ 0\le \ell < n,
  \]
  for arrays $A,B\in\mathbb{C}^{m\times n}$.
\end{theorem}
From radix-splitting the Cooley-Tukey, Pease and Stockham FFT algorithms as well as higher level algorithms like the six-step framework can be derived.
For high-performance implementations of FFT~\cite{Takahashi2019,VanLoan1992}, there are generally at least three layers of radix-splitting accounting for memory hierarchies and vectorization:
\begin{itemize}
\item \textbf{High-level framework.} The direct application of Theorem~\ref{thm:radix_splitting} splits the large DFT of size $n=n_1 n_2$ into multi-column or multi-row DFTs of size $n_1$ and $n_2$, which fit into the cache individually.
\item \textbf{Iterative radix-splitting.} For each DFT of size $n_i$, an integer factorization $n_i=p_1\cdots p_t$ is selected and an iterative radix-splitting is performed, 
\begin{align*}
  &L_0 = 1,\ r_0=n_i\\
  &\textup{for } q = 1,\ldots, t:\\
  &    \quad L_q = L_{q-1} p_q,\quad r_q = r_{q-1} / p_q\\
  &    \quad \textup{compute } F_{L_q} x_{r_q\times L_q}^\top
        \textup{ from } F_{L_{q-1}} x_{r_{q-1}\times L_{q-1}}^\top\\
  &\textup{end}
\end{align*}
The arrays stay in cache throughout this stage, thereby improving data reuse.
\item \textbf{Low-level kernel.} For each stage $q$ in the loop, a micro-kernel based on the Cooley-Tukey, Pease or Stockham algorithm computes the intermediate DFT with radix $p_q$.
  The micro-kernels are usually highly optimized with explicit vectorization and for this reason, radices $p$ are restricted to small primes and powers thereof.
\end{itemize}

\subsection{Low-level kernel}\label{sec:stockham}
Auto-sort frameworks like the Stockham algorithms are particularly effective on vector hardware, because they access memory contiguously and avoid expensive data rearrangement like the bit-reversal permutation of the Cooley-Tukey variant.
With $n = L r$, $L^* = L / p$, $r_* = r p$, the radix-$p$ kernel of the decimation-in-frequency (DIF) Stockham algorithm reads
\begin{equation}\label{eq:stockham_serial}
  \begin{aligned}
    \textbf{for } & j = 0,\ldots, L^* - 1: \\
                  & \Omega_{L^*,p}^j = \diag (1, \omega_n^j, \ldots, \omega_n^{j(p-1)})\\
                  & \textbf{for }  k = 0,\ldots, r - 1:\\
                  & \qquad
                    \begin{pmatrix}
                      y_{j r_* + k} \\ y_{j r_* + r + k} \\ \vdots
                      \\ y_{j r_* + (p - 1) r + k}
                    \end{pmatrix}
                    = \Omega_{L^*,p}^j \, F_p
                    \begin{pmatrix}
                      x_{j r + k} \\ x_{(L^* + j) r + k} \\ \vdots
                      \\ x_{(L^*(p-1) + j) r + k}
                    \end{pmatrix} \\
                  & \textbf{end}  \\
    \textbf{end}  & 
  \end{aligned}
\end{equation}




The inner loop features unit-stride read and write accesses at $p$ different locations of $x$ and $y$ respectively.
To obtain a comprehensible algorithm in terms of arrays, let
\[
  x_{L^* r \times p} = \begin{pmatrix} X_0 \\ \vdots \\ X_{L^*-1} \end{pmatrix},\quad
  y_{r \times L} = \left( Y_0 \mid \cdots \mid Y_{L^*-1} \right),\quad
\]
be the blocking with $X_j, Y_j \in \mathbb{C}^{r \times p}$.
Note that $X_j$ and $Y_j$ have column-major ordering, but the columns of $X_j$
have a distance of $L^*r=n/p$ between them instead of $r$.
The inner loop in the Stockham algorithm~\eqref{eq:stockham_serial} can then be written as a matrix-matrix multiplication,
\begin{equation}\label{eq:stockham_batched}
  \begin{aligned}
    \textbf{for } & j = 0,\ldots, L^* - 1: \\
                  & Y_j^\top = \Omega_{L^*,p}^j \, F_p X_j^\top\\
    \textbf{end}  & 
  \end{aligned}
\end{equation}
This formulation suggests that the Stockham algorithm is a batched matrix-matrix product combined with row-scaling.

\subsection{Mapping the three-layered FFT onto RISC-V}
\begin{figure}[htbp]
  \centering
  \includegraphics{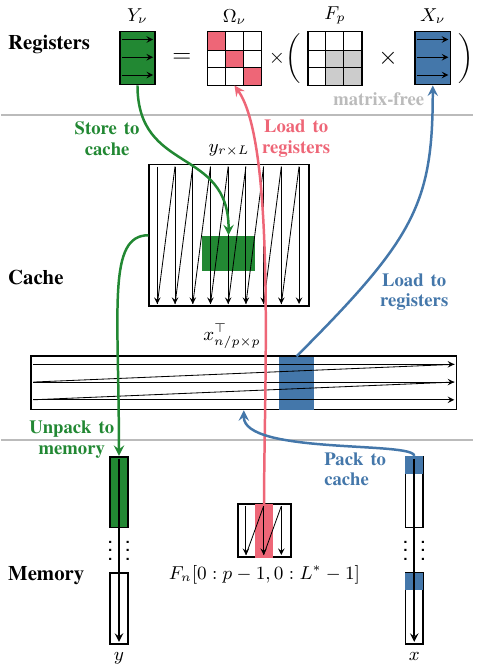}
  \caption{Data movement of the three-layered FFT.}\label{fig:data_movement}
\end{figure}

To understand how the FFT algorithm maps onto hardware, a RISC-V platform with at least one level of cache and RVV~1.0 support with a vector length spanning $\nu$ floating point numbers of desired precision is considered.
Figure~\ref{fig:data_movement} visualizes the data movement of the three-layered FFT discussed in Section~\ref{sec:radix_splitting} with a six-step framework at the top level and the DIF Stockham algorithm implementing~\eqref{eq:stockham_batched} at lower levels.

%% file: vectorization.tex
\section{Vectorization with RVV}\label{sec:vectorization}
Alongside effective cache utilization via data repacking, the optimization and vectorization of the low-level kernels are the main drivers of performance.
Since complex numbers are commonly not supported natively by the hardware, a formulation in purely real terms is necessary.
As the complex floating-point datatype found in most programming languages consists of two floating point numbers for the real and imaginary part, a complex array $x\in\mathbb{C}^n$ takes the form of the real array
\[
  x_{\mathbb{R}} = x \otimes \begin{pmatrix} \real \\ \imag \end{pmatrix} = 
  \begin{pmatrix} \real x_0 \\ \imag x_0 \\ \vdots \\
    \real x_{n-1} \\ \imag x_{n-1} \end{pmatrix} \in\mathbb{R}^{2n}
\]
in memory.
This so called interleaved format is the most common and it is assumed that the source and destination arrays are present in this format.
Certainly, there are of course other ways of storing the intermediate complex data present in cache or vector registers.
Here, the segmented or split format
\[
  \begin{pmatrix} \real \\ \imag \end{pmatrix} \otimes\, x = 
  \begin{pmatrix} \real x \\ \imag x\end{pmatrix}
\]
is studied as an alternative, because RVV-ready hardware is able to convert between the interleaved and segmented formats natively via strided~(\texttt{v*se}) or segmented~(\texttt{v*seg}) vector load and store instructions or vector shuffle~(\texttt{vslide}) and permutation~(\texttt{vrgather}) instructions.

In the real domain, the discrete Fourier matrix $F_p$ is the real $2p\times 2p$-matrix
\[
  F_{p,\mathbb{R}} = F_p\, \otimes \begin{pmatrix} \real & - \imag \\
    \imag & \real \end{pmatrix}.
\]
Note that in its real form, $F_{p,\mathbb{R}}$ is sparse due to many entries being purely real or imaginary.
For example, half of the entries of $F_{2,\mathbb{R}}$ consist of zeros and the remaining entries are either $1$ or $-1$, enabling optimizations for matrix multiplications.
As most of these optimizations are independent of vectorization, they are omitted here and the reader is referred to~\cite{VanLoan1992} for details.

The discussion in Section~\ref{sec:stockham} has shown that for the vectorization of the Stockham kernel, it is sufficient to consider the prototypical micro-kernel
\begin{equation}\label{eq:micro_kernel}
 \begin{pmatrix} y_0^\top \\ \vdots \\ y_{p-1}^\top \end{pmatrix}  = \Omega F_p \begin{pmatrix} x_0^\top \\ \vdots\\ x_{p-1}^\top \end{pmatrix}
\end{equation}
with row-vectors $y^\top_j, x^\top_j \in \mathbb{C}^{m}$ and diagonal twiddle matrix $\Omega\in \mathbb{C}^{p\times p}$.

In the following, three vectorization strategies for the micro-kernel~\eqref{eq:micro_kernel} are proposed based on the distinction between interleaved and segmented formats.

\subsection{Interleaved Strategy}
Recall that a single vector register holds $\nu$ floating point numbers, so $\nu/2$ complex floating point numbers at most.
Setting $m=\nu/2$ and assuming that $x_j^\top$ are present in interleaved format in memory, each row is loaded with a regular unit-stride vector load (\texttt{vle}) into a single vector register, i.e.
\[
  \chi_j =
  \begin{pmatrix}
    \real x_{j,0} & \imag x_{j,0}  & \cdots & \real x_{j,\nu/2} & \imag x_{j,\nu/2}
  \end{pmatrix}
\]
Once the rows are loaded, the butterfly multiplication is carried out,
\[
  \begin{pmatrix}
    {(\zeta_{0})}_{2\times \nu/2} \\
    \vdots \\
    {(\zeta_{p-1})}_{2\times \nu/2}
  \end{pmatrix}
  =
  F_{p,\mathbb{R}}
  \begin{pmatrix}
    {(\chi_{0})}_{2\times \nu/2} \\
    \vdots \\
    {(\chi_{p-1})}_{2\times \nu/2}
  \end{pmatrix},
\]
where the vector registers are reshaped as column-major ordered tiles
\[
  {(\chi_{j})}_{2\times \nu/2} =
  \begin{pmatrix}
      \real x_{j,0} & \cdots & \real x_{j,\nu/2} \\
      \imag x_{j,0} & \cdots & \imag x_{j,\nu/2}
  \end{pmatrix}.
\]
The butterfly computation involves multiplying complex floating point numbers $\omega$ with tiles $\chi_{2\times \nu/2}$, i.e. in real terms
\begin{align*}
  \begin{pmatrix}
    \real \omega & - \imag \omega \\ \imag \omega & \real \omega
  \end{pmatrix}
  \chi_{2\times \nu/2}
  &=
    (\real \omega) \chi_{2\times \nu/2}\\
  &\quad+ (\imag \omega)
  \begin{pmatrix}
    0 & -1 \\ 1 & 0
  \end{pmatrix}
  \chi_{2\times \nu/2}.
\end{align*}
While the real-valued scalar-vector-multiplications are computed directly~(\texttt{vfmacc.vf}), the application of the rotation matrix is realized via a permutation instruction~(\texttt{vrgather}) or masked vector slide instructions~(\texttt{vslidedown} and \texttt{vslideup} with mask undisturbed policy \texttt{vmu}).

In the next stage, the intermediate results are multiplied with the pre-loaded twiddle factors,
\[
  \begin{pmatrix}
    {(\upsilon_{0})}_{2\times \nu/2} \\
    \vdots \\
    {(\upsilon_{p-1})}_{2\times \nu/2}
  \end{pmatrix}
  =
  \Omega_{\mathbb{R}}
  \begin{pmatrix}
    {(\zeta_{0})}_{2\times \nu/2} \\
    \vdots \\
    {(\zeta_{p-1})}_{2\times \nu/2}
  \end{pmatrix},
\]
which amounts to $p$ independent complex scalar-vector-multiplications~(\texttt{vfmacc.vf}) to be calculated as before.
Finally, the results are stored back to cache using unit-stride vector stores~(\texttt{vse}),
\[
  \begin{pmatrix}
    \real y_{j,0} & \imag y_{j,0}  & \cdots & \real y_{j,\nu/2} & \imag y_{j,\nu/2}
  \end{pmatrix}
  = \upsilon_j.
\]
For the real Stockham kernel, this store operation becomes more intricate if the result vectors $y_j^\top$ cross packing boundaries.
However, this can be generally avoided for short vector lengths by padding appropriately.
In total, at least $2p$ vector registers are required for loading and storing the data with additional auxiliary vector registers needed for the butterfly and twiddle factor multiplications.

\subsection{Segmented Strategy}
For now, the source and destination arrays $x_j^\top$ and $y_j^\top$ are still assumed to be in the interleaved format in memory.
The idea behind the segmented approach is that two vector registers can hold $\nu$ complex floating point numbers by splitting the real and imaginary parts.
Thus, by setting $m=\nu$ and using strided or segmented~(\texttt{vlseg}) instead of unit-stride vector loads, the real and imaginary part of each row are loaded into two vector registers,
\[
  \begin{pmatrix}
    \chi_{j,\real{}} \\
    \chi_{j,\imag{}} \\
  \end{pmatrix}
  =
  \begin{pmatrix}
      \real x_{j,0} & \cdots & \real x_{j,\nu} \\
      \imag x_{j,0} & \cdots & \imag x_{j,\nu}
  \end{pmatrix}.
\]
With real and imaginary parts split, the butterfly multiplication
\[
  \begin{pmatrix}
    \zeta_{0,\real{}} \\
    \vdots \\
    \zeta_{p-1,\imag{}}
  \end{pmatrix}
  =
  F_{p,\mathbb{R}}
  \begin{pmatrix}
    \chi_{0,\real{}} \\
    \vdots \\
    \chi_{p-1,\imag{}}
  \end{pmatrix},
\]
involves only real-valued scalar-vector multiplications~(\texttt{vfmacc.vf}).
Indeed, multiplying a complex floating-point number $\omega$ with a pair of vector registers $\zeta_{\real{}},\zeta_{\imag{}}$ is straight-forward,
\[
  \begin{pmatrix}
    \real \omega & - \imag \omega \\ \imag \omega & \real \omega
  \end{pmatrix}
  \begin{pmatrix}
    \zeta_{\real{}} \\
    \zeta_{\imag{}}
  \end{pmatrix}
  =
  \begin{pmatrix}
    (\real \omega) \zeta_{\real{}} - (\imag \omega) \zeta_{\imag{}}\\
    (\imag \omega) \zeta_{\real{}} + (\real \omega) \zeta_{\imag{}}\\
  \end{pmatrix},
\]
and does not require shuffle operations.

Once the twiddle factors are multiplied,
\[
  \begin{pmatrix}
    \upsilon_{0,\real{}} \\
    \vdots \\
    \upsilon_{p-1,\imag{}}
  \end{pmatrix}
  =
  \Omega_{\mathbb{R}}
  \begin{pmatrix}
    \zeta_{0,\real{}} \\
    \vdots \\
    \zeta_{p-1,\imag{}}
  \end{pmatrix},
\]
the results are converted back into the interleaved format using segmented vector stores~(\texttt{vsseg}),
\[
  \begin{pmatrix}
    \real y_{j,0} & \cdots & \real y_{j,\nu} \\
    \imag y_{j,0} & \cdots & \imag y_{j,\nu}
  \end{pmatrix}
  =
  \begin{pmatrix}
    \upsilon_{j,\real{}} \\
    \upsilon_{j,\imag{}} \\
  \end{pmatrix}.
\]
As $m$ is doubled compared to the interleaved strategy, at least $4p$ instead of $2p$ vector registers are needed for the segmented strategy.


\subsection{Mixed Strategy}
The fundamental difference between interleaved and segmented strategy lies in how and when the permutation operations required for complex arithmetic take place in the kernel.
While in the interleaved strategy a vector shuffle~(\texttt{vslide} or \texttt{vrgather}) is part of every complex multiplication, in the segmented strategy the splitting of real and imaginary parts is fused with the vector loads and stores~(\texttt{v*seg}).
Whether one strategy beats the other depends on the cost difference between unit-stride vector loads/stores and shuffle instructions on the one side and segmented loads/stores on the other.

However, there is a hidden redundancy, because the iterative radix-splitting procedure requires only the final output but not the intermediate results to be in the interleaved format.
By switching to the segmented format once during radix-splitting and converting back in the final iteration, a potentially large part of permutation operations can be saved.
A similar strategy is proposed for AVX-512 in~\cite{Popovici2017}.

Under the assumption that $m=\nu$ and the vector length $\nu$ divides the batch column dimension $r_{q}$ for $q\ge q^*$ on-wards, the mixed strategy diverges from the interleaved and segmented strategies in the $q^*-1$-th iteration by storing the split real and imaginary results in the segmented instead of the interleaved format, i.e.
\[
  y_{j,\mathbb{R}}^\top = 
  \begin{pmatrix}
    \real y_{j,0} & \cdots & \real y_{j,\nu} &
    \imag y_{j,0} & \cdots & \imag y_{j,\nu}
  \end{pmatrix}.
\]
When coming from the interleaved strategy, this can be achieved by reordering data inside the vector registers with a permutation instruction~~(\texttt{vrgather}) prior to storing.
In case of the segmented strategy, it is sufficient to replace segmented~(\texttt{vsseg}) with two unit-stride vector stores~(\texttt{vse}).

From the $q^*$-th iteration onward, both source and destination arrays $x_j^\top$ and $y_j^\top$ stay in the segmented format such that unit-stride vector loads and stores can be used to access the real and imaginary parts directly, i.e. for loading~(\texttt{vle})
\[
  \left(
    \chi_{j,\real{}}\ \chi_{j,\imag{}} 
  \right)
  =
  \left(
      \real x_{j,0}\, \cdots\, \real x_{j,\nu} \
      \imag x_{j,0}\, \cdots\, \imag x_{j,\nu}
  \right)
\]
and storing~(\texttt{vse})
\[
  \left(
    \real y_{j,0}\, \cdots\, \real y_{j,\nu} \
    \imag y_{j,0}\, \cdots\, \imag y_{j,\nu}
  \right)
  =
  \left(
    \upsilon_{j,\real{}}\
    \upsilon_{j,\imag{}} 
  \right).
\]
As a result, the computational phase is identical to that of the segmented approach and the kernels are free of permutation operations.

Only for the final iteration of radix-splitting the kernels is modified again, since the results need to be converted back to the interleaved format.
This is accomplished with segmented vector stores~(\texttt{vsseg}) like in the segmented strategy.

%% file: benchmarks.tex
\section{Benchmarks}\label{sec:benchmarks}
To assess the viability of the three vectorization strategies outlined in Section~\ref{sec:vectorization}, they are benchmarked on five state-of-the-art RISC-V CPUs with support for RVV~1.0.
The SpacemiT K1 with its in-order X60 architecture is one of the first widely available RISC-V CPUs with full RVV~1.0 support implementing a vector length (VLEN) of 256 bits.
Its successor, the SpacemiT K3 features a heterogeneous design with two types of cores, the out-of-order X100 cores with a 256-bit VLEN dubbed high-performance cores and the in-order A100 cores with 1024-bit long vectors targeted towards lower-precision applications.
The Sophon SG2044 is a server-grade, 64-core processor equipped with out-of-order C920v2 cores that utilize a 128-bit VLEN.
Lastly, the Tenstorrent Blackhole accelerator device contains besides their proprietary Tensix cores several SiFive X280 cores, which are in-order CPUs with a 512-bit VLEN.
Table~\ref{tab:processor_specs} lists the specifications and some experimentally gathered metrics of the RISC-V CPUs taken from~\cite{RVV_ISC26}.
For more details and further benchmarks on these RISC-V CPUs, the interested reader is kindly asked to consult this reference.

\begin{table}[htb]
  \centering
  \caption{RISC-V processors used in the benchmarks (see also~\cite{RVV_ISC26}).
    When caches are shared, the size is indicated per $n$ cores (/$n$c).}
  \label{tab:processor_specs}
  \scriptsize
  \begin{tabularx}{\linewidth}{X !{\ } c c c c c c}
    \toprule
    & \multicolumn{3}{c}{\textbf{SpacemiT}} & \textbf{Sophon} & \textbf{Tenstorrent}\\
    \cmidrule(r){2-4} \cmidrule(r){5-5} \cmidrule(r){6-6}
    \textbf{Metric} & \textbf{K1} & \textbf{K3} & \textbf{K3} & \textbf{SG2044} & \textbf{Blackhole} \\
    \midrule
    \textbf{Release} & 04/2024 & 04/2026 & 04/2026 & 02/2025 & 04/2025\\
    \textbf{Arch.} & X60 & X100 & A100 & C920v2 & X280\\
    \textbf{Frontend} &  2-way iO & 4-way OoO & 2-way iO & \makecell[l]{3-dispatch/\\4-commit/\\8-issue OoO} & 2-way iO\\
    \textbf{\#~Cores} & 8 & 8 & 8 & 64 & 4x4\\
    \textbf{Frequency} \unit{\giga\hertz} & \num{1.6} & \num{2.2} & \num{1.8} & \num{2.6} & \num{1.75}\\
    \textbf{VLEN} \unit{\bit} & 256 & 256 & 1024 & 128 & 512\\
    \textbf{DLEN} \unit{\bit} & 256 & 256 & 256 (FP64) & 256 & 256\\
    \textbf{Peak \unit{\giga FLOP/\second} per~core~(FP64)} & \num{12.8} & \num{17.6} & \num{14.4} & \num{20.8} & \num{14}\\
    \midrule
    \textbf{L1d~size} \unit{\kibi\byte} & \num{32} & \num{64} & \num{64} & \num{64} & \num{32} \\
    \textbf{L1d~speed} \unit{\giga\byte/\second} & \num{21.1} & \num{44.5} & \num{79.3} & \num{35.7} & \num{55.9} \\
    \midrule
    \textbf{L2~size} \unit{\kibi\byte} & \num{512}/4c & \num{4096}/4c & \num{8192}/8c & \num{2048}/4c & \num{128}/1c\\
    \textbf{L2~speed} \unit{\giga\byte/\second} & \num{9.6} & \num{28.8} & \num{24.9} & \num{28.0} & \num{55.8}\\
    \midrule
    \textbf{L3~size} \unit{\mebi\byte} & - & - & - & \num{64}/64c & \num{2}/4c\\
    \textbf{L3~speed} \unit{\giga\byte/\second} & - & - & - & \num{5.6} & \num{25.0}\\
    \bottomrule
  \end{tabularx}
\end{table}

In the following, the complex-to-complex 1D-DFT of size $n$ discussed throughout this article is chosen as the benchmark problem.
Because vectorization is the focus, multi-threading is disabled and the size $n$ is chosen such that the FFT in double precision can be computed completely in cache.
This means that the FFT skips data repacking as part of higher-level frameworks and only involves the radix-splitting stage with vectorized Stockham kernels.
Nonetheless, the full DFT and not merely individual kernel steps are computed.
To ensure adequate accuracy in the measured results, every metric is collected over a large number of runs and averaged afterwards.
The code is written in C and uses RVV's C-intrinsics for the explicit vectorization of the Stockham kernels.
Compilation is performed with GCC~16.1.0~\cite{GCC16.1} and \texttt{-O3 -march=rv64gcv}.
Thanks to RVV's vector-length agnosticism, the same binary works natively with all test platforms despite varying vector lengths.

\subsection{Individual performance}
The first set of benchmarks looks at the individual performance of the interleaved, segmented and mixed vectorization strategies on the five RISC-V CPUs.
Since the performance in \unit{FLOP/\second} of the FFT is highly dependent on the chosen radices $p_q$ for the given transform size $n=p_1 \cdots, p_t$, the sequence of radices is chosen independently from the vectorization strategy.
For the same reason, the observed performance can vary substantially by only changing $n$ slightly, as some radices perform better than others depending on the hardware.
To reasonably compare the results visually, the figures below show smoothed curves extracted via filtering of the raw performance data, while the raw data is drawn in the background with markers only.
Note that the performance numbers in \unit{FLOP/\second} reported here are precise and not estimates, because the actual number of floating point operations involved in the computations is used instead of the upper bound $5n\log_2 n$.

\subsubsection{SpacemiT K1 -- X60}


\begin{figure*}[p]
  \centering
  \begin{subfigure}[b]{0.45\textwidth}
    \centering
    \def\plotdata{./figures/data/k1_x60_processed.csv}
    \def\plottitle{SpacemiT K1 -- X60}
    \def\plotlegendpos{south west}
    \includegraphics[width=\textwidth]{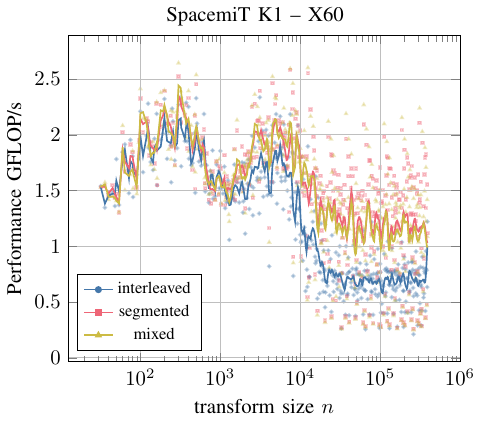}
    \caption{SpacemiT K1 -- X60}
    \label{fig:k1}
  \end{subfigure}
  \hfill
  \begin{subfigure}[b]{0.45\textwidth}
    \centering
    \def\plotdata{./figures/data/sg2044_processed.csv}
    \def\plottitle{Sophon SG2044 -- XuanTie C920v2}
    \def\plotlegendpos{south west}
    \includegraphics[width=\textwidth]{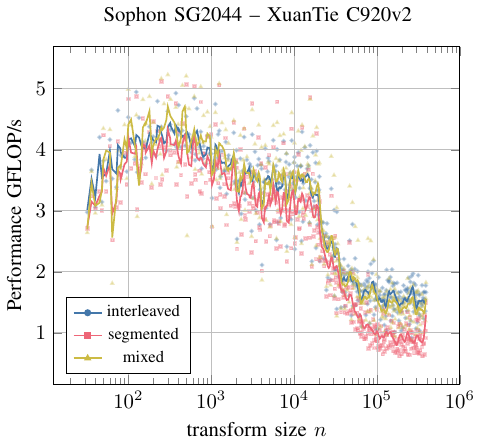}
    \caption{Sophon SG2044}
    \label{fig:sg2044}
  \end{subfigure}
  
  \begin{subfigure}[b]{0.45\textwidth}
    \centering
    \def\plotdata{./figures/data/k3_x100_processed.csv}
    \def\plottitle{SpacemiT K3 -- X100}
    \def\plotlegendpos{south west}
    \includegraphics[width=\textwidth]{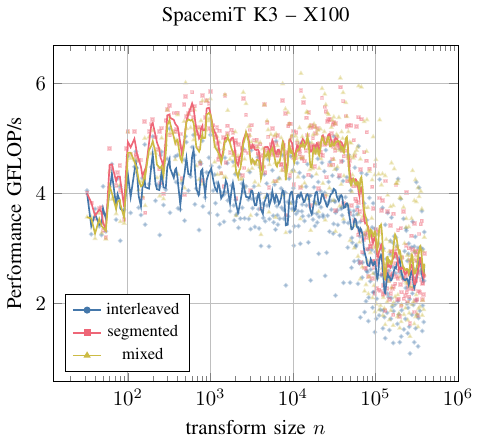}
    \caption{SpacemiT K3 -- X100}
    \label{fig:k3_x100}
  \end{subfigure}
  \hfill
  \begin{subfigure}[b]{0.45\textwidth}
    \centering
    \def\plotdata{./figures/data/k3_a100_processed.csv}
    \def\plottitle{SpacemiT K3 -- A100}
    \def\plotlegendpos{north west}
    \includegraphics[width=\textwidth]{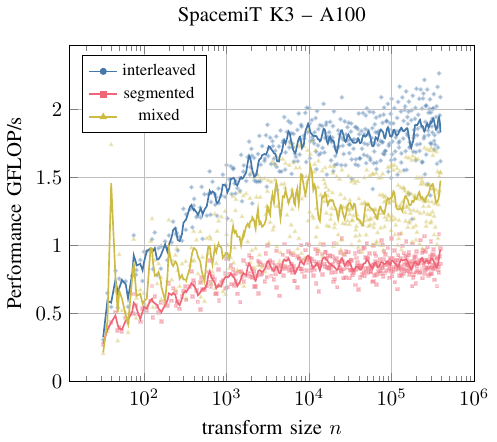}
    \caption{SpacemiT K3 -- A100}
    \label{fig:k3_a100}
  \end{subfigure}

  \begin{subfigure}[b]{0.45\textwidth}
    \centering
    \def\plotdata{./figures/data/sifive_processed.csv}
    \def\plottitle{Tenstorrent Blackhole -- SiFive X280}
    \def\plotlegendpos{south west}
    \includegraphics[width=\textwidth]{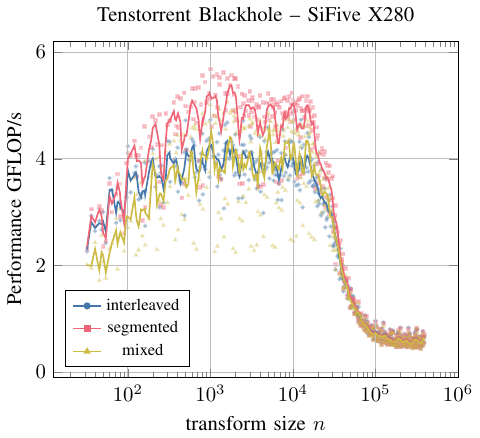}
    \caption{SiFive X280 core of Tenstorrent Blackhole}
    \label{fig:sifive}
  \end{subfigure}

  \caption{Single core 1D-FFT performance across RISC-V platforms. Note the varying y scales.}
  \label{fig:all_cores}
\end{figure*}

The first candidate is the SpacemiT K1 with its X60 core shown in Figure~\ref{fig:k1}.
It reaches its highest performance of around 2-2.5 \unit{\giga FLOP/\second} for small $n<512$ with the mixed strategy, although the other two strategies are not far behind.
At the L1 cache boundary ($n\approx 1024$), there is a noticeable drop of performance to 1.5 \unit{\giga FLOP/\second} for all strategies, which is probably related to hardware issue acknowledged by SpacemiT\footnote{\url{https://forum.spacemit.com/t/topic/575} (in Chinese)}.
For larger $n>1024$ in L2, the three approaches diverge with the segmented and mixed consistently outperforming the interleaved vectorization strategy.
This can be explained by the decrease in memory bandwidth going from L1 to L2 cache utilizing unit-stride vector instructions to the level attained by segmented instructions~\cite{RVV_ISC26}.
In other words, the penalty of segmented instructions over unit-stride instructions disappears in L2, such that the interleaved approach loses due to the overhead of extra permutation instructions.
Once the L2 cache boundary is breached ($n\approx 8192$), the average performance falls to around 0.5 to 1.2 \unit{\giga FLOP/\second} and the lead of the segmented and mixed approaches becomes even more pronounced.

\subsubsection{Sophon SG2044 -- XuanTie C920v2}


In Figure~\ref{fig:sg2044}, the results for the XuanTie C920v2 core found in the Sophon SG2044 are depicted.
Overall, the three vectorization strategies show similar performance profiles with high fluctuations for small sizes.
A similar dynamic pattern has been observed in~\cite{RVV_ISC26} for the memory bandwidth of memcpy.
This suggests that the memory bandwidth is the limiting factor and not the permutation or arithmetic vector pipelines.
With either vectorization approach, the performance reaches its maximum of around 4 \unit{\giga FLOP/\second} in L1 cache and then decreases to 2 \unit{\giga FLOP/\second} in L2.
Outside L2, performance further deteriorates to below 2 \unit{\giga FLOP/\second}, although less severe for interleaved and mixed kernels.

\subsubsection{SpacemiT K3 -- X100}


The X100 cores of the SpacemiT K3 show a significant performance boost over its predecessor with a maximum average performance of 5-6 \unit{\giga FLOP/\second} for small $n<2048$ in L1, see Figure~\ref{fig:k3_x100}.
Similar to the SpacemiT K1, the segmented and mixed strategies yield higher performance than the interleaved one, albeit even in L1 cache.
From the limit of the L2 cache at $n\approx 32768$ on-wards, the performance declines steadily to around 2 \unit{\giga FLOP/\second}, with the gap between the three approaches disappearing.
In contrast to the K1, here the mixed strategy cannot capitalize on the superior bandwidth of unit-stride over segmented instructions indicating further opportunities for optimization.

\subsubsection{SpacemiT K3 -- A100}\label{sec:a100}


The second type of core found on the SpacemiT K3, the A100, has a very distinct performance profile, see Figure~\ref{fig:k3_a100}.
Unlike the X60 and X100 cores, the performance of the A100 core increases with $n$ and reaches it maximum at around 1.5-2 \unit{\giga FLOP/\second} in L2.
Its relatively poor numbers, especially in L1 cache, can be attributed to frequent switching between arithmetic and memory instructions in FFT kernels, which have been reported to degrade performance on the A100~\cite{RVV_ISC26}.
Although this could be mitigated to some extend by loop unrolling for larger $n$, i.e. increasing $m$ in the micro-kernel~\ref{eq:micro_kernel}, the ratio between arithmetic to memory instructions stays unchanged, which ultimately limits the achievable throughput.
As the segmented loads and stores on the A100 only attain a fraction of the memory bandwidth of the unit-stride variants, the interleaved strategy is outperforming both the segmented and mixed variants.
The mixed approach catches up to the interleaved one for large $n>10^5$ as the number of radix-splitting iterations involving only unit-stride vector instructions increases.

\subsubsection{Tenstorrent Blackhole -- SiFive X280}


As shown in Figure~\ref{fig:sifive}, the SiFive X280 cores of the Tenstorrent Blackhole demonstrate a robust throughput for small to medium sizes $n<16384$ fitting into cache, peaking at roughly 4-5.5 \unit{\giga FLOP/\second} with the segmented approach leading.
The fact that segmented loads and stores not only avoid a penalty, but are actually faster than their unit-stride variants~\cite{RVV_ISC26, JUFFTE_ISC26}, explains the observable edge of the segmented over the interleaved and mixed strategies.
The mixed approach, however, does not always profit from its theoretical advantage over the interleaved one, as certain transform sizes suffer from serious performance degradation.
Outside the last-level-cache, all three variants experience substantial loss of performance to less than 0.5 \unit{\giga FLOP/\second} as the DRAM latency dominates the computation.

\subsection{Auto-vectorization by compiler}

\begin{figure}[htb]
  \centering
  \includegraphics{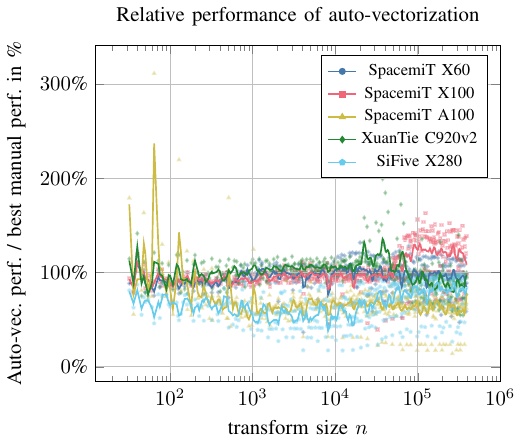}
  \caption{Auto-vectorization with GCC 16.1.0 and \texttt{-O3 -march=rv64gcv} compared against manual vectorization.}\label{fig:autovec}
\end{figure}

Instead of the manual vectorization with RVV C-intrinsics, modern compilers offer excellent auto-vectorization capabilities.
In Figure~\ref{fig:autovec}, the FFT performance utilizing Stockham kernels auto-vectorized with GCC 16.1.0~\cite{GCC16.1} and options \texttt{-O3 -march=rv64gcv} is compared against the best performing manual implementation among interleaved, segmented and mixed.
While the auto-vectorized approach is not able to keep up with manual vectorization on the SpacemiT K3 A100 and SiFive X280 cores, it is very competitive on the remaining platforms, often reaching or even yielding higher performance like on the SpacemiT K3 X100 for large transform sizes.

\subsection{Performance overview}

\begin{figure}[htb]
  \centering
  \includegraphics{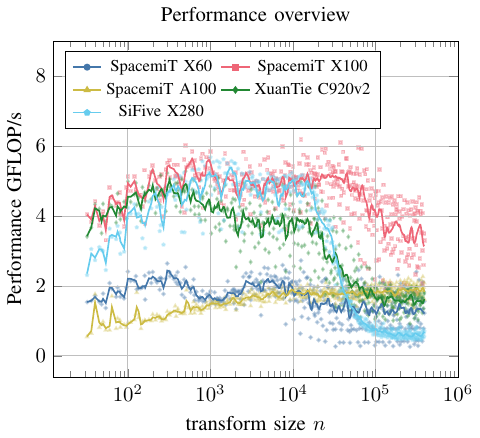}
  \caption{Best performance among vectorization variants for every platform.}\label{fig:tuning}
\end{figure}

Figure~\ref{fig:tuning} gives an overview of the FFT performance across all tested platforms.
Per transform size $n$, the performance of the best vectorization strategy for each CPU is taken as a datapoint, including auto-vectorization as a fourth strategy.
The SpacemiT X100 cores are the fastest for almost the entire range and only the XuanTie C920v2 and SiFive X280 cores can compete for small $n<512$ to medium $n<16384$ respectively.
Despite featuring high cache bandwidth and comparable theoretical FP64 throughput, the SpacemiT A100 only achieves low performance, which indicates that further optimizations are required as outlined in Section~\ref{sec:a100}.
For large transform sizes, the performance decreases for all platforms except for the SpacemiT A100 as the movement from and to DRAM becomes the main bottleneck in the computation.
The plot also shows that performance fluctuations with respect to $n$ can be lessened by choosing the vectorization path depending on $n$ dynamically instead of fixing it for all $n$.
Such auto-tuning framework is for instance part of FFTW3's planning stage~\cite{FFTW3}.

\subsection{Efficiency}
\begin{figure}[hbt]
  \centering
  \includegraphics{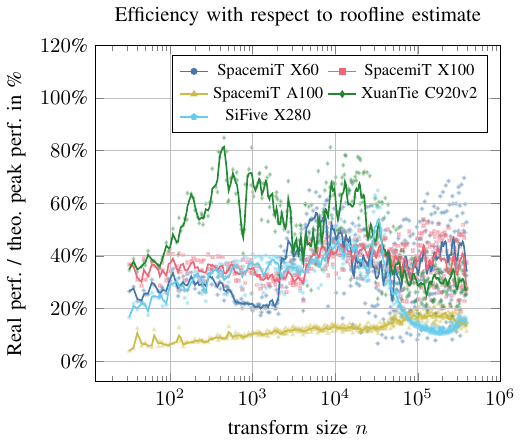}
  \caption{Efficiency as relative performance of best variant with respect to theoretical maximum from roofline model.}\label{fig:efficiency}
\end{figure}

To put the absolute performance numbers into perspective, the theoretical maximum performance $P_{\textup{roof}}(n)$ for given transform size $n$ is estimated via a simple roofline model,
\[
  P_{\textup{roof}}(n) = \min \left(P_{\textup{peak}}, \frac{\textup{FLOP}(n)}{\textup{MEMOP}(n)} B(n) \right),
\]
where
\begin{itemize}
    \item $P_{\textup{peak}}$ is the peak performance of the platform,
    \item $\textup{FLOP}(n)$ and $\textup{MEMOP}(n)$ are respectively the number of floating point operations and Bytes read and written for a FFT of length $n$,
    \item and $B(n)$ is the maximum bandwidth in \unit{Bytes/\second} measured experimentally for a memcpy of a complex double precision array of length $n$.
\end{itemize}
Recall that $\textup{FLOP}(n)$ and $\textup{MEMOP}(n)$ are the same for all vectorization strategies.
Figure~\ref{fig:efficiency} depicts the performance of the best performing strategy as a percentage of the theoretical maximum $P_{\textup{roof}}$ for the corresponding platform.
All in all, there is no clear pattern to be observed across the different RISC-V processors.
In L1 cache, the Sophon SG2044 is the most efficient with reaching up to 80\% percent efficiency, despite being in absolute numbers as fast as the SpacemiT X100 and the SiFive X280.
The latter as well as the SpacemiT X60 reach up to 40\% efficiency in L1, while the SpacemiT A100 lags far behind with less than 20\% efficiency.
Once the computations extend to L2, all test platform see an increase in efficiency to 40-60\% except for the SpacemiT A100.
This indicates that the latency increase from L1 to L2 can be offset to a certain degree by increasing inner loop lengths in radix-splitting, but an apparent scheduling issue effectively limits the attainable efficiency.
Indeed, the Stockham kernels exhibit intricate computational dependencies in the arithmetic stage of butterfly and twiddle multiplications, suggesting that further optimizations like instruction reordering and loop unrolling may be required to reach the theoretical roofline.
With the transform size exceeding the cache bounds, the efficiency drops due to the heavy penalty from cache misses.
This is to be expected, as the data repacking stage outlined in Section~\ref{sec:radix_splitting} is skipped, thereby forfeiting cache locality.
Nonetheless, the Sophon SG2044 and the SpacemiT X60 and X100 are still able to maintain around 30-40\% percent of efficiency on average.

%% file: conclusion.tex
\section{Conclusion and Outlook}
The results presented here demonstrate how the RISC-V Vector Extension (RVV) can be utilized effectively to accelerate performance-critical kernels in FFTs across new RISC-V hardware.
From the viewpoint of algorithm design, the three proposed vectorization approaches show how special features of the vector extension enable new ways of conceptualizing and implementing high-performance micro-kernels.
The benchmarks across various RISC-V platforms justify this undertaking, as they reveal that the considered vectorization paths behave vastly different depending on the characteristics of the hardware.
Thus, it is necessary for developers of mathematical software to explore and implement various optimization strategies in order to ensure high-performance across a diverse micro-processor ecosystems like RISC-V.
On the other hand, the hardware needs to provide efficient ways of de-interleaving complex floating-point numbers with segmented loads and stores or shuffle permutations to enable high-performance for FFTs in the first place.
The benchmark results suggest that an auto-tuning framework capable of picking the best kernels at run-time may improve performance substantially on average.
Consequently, the authors will integrate auto-tuning functionality together with optimized kernels into the next release of their open-source juFFTE~\cite{JUFFTE_ISC26} library found under \url{https://github.com/FZJ-JSC/juFFTe}.

\subsection{Acknowledgements} 
The authors gratefully acknowledge the Monte Cimone project~\cite{MonteCimoneSG2044} for providing access to the Sophon SG2044 compute nodes used in this work. 
Funding for parts of this work has been received from EuroHPC’s project DARE SGA 1 under Grant Agreement No.~101202459.